\documentclass[aps,pra,reprint,groupedaddress,floatfix]{revtex4-2}
\usepackage{graphicx}
\usepackage{amsmath,amssymb}
\usepackage{xcolor}
\definecolor{apsblue}{HTML}{2E3092}
\usepackage[
  unicode=true,
  colorlinks=true,
  linkcolor=apsblue,
  citecolor=apsblue,
  urlcolor=apsblue,
  filecolor=apsblue,
  bookmarksnumbered=true,
  bookmarksopen=true,
  bookmarksopenlevel=2,
  breaklinks=true,
  pdftitle={Exploring the Phase Diagram of the Extended Su--Schrieffer--Heeger Spin Model on a Digital Quantum Processor},
  pdfauthor={Xue Qiu, Yijie Han, Yijiang Liang, and Jinlong Yu}
]{hyperref}
\usepackage{bookmark}
\bookmarksetup{open,openlevel=2}
\makeatletter
\def\addcontents@abstract{}
\preto\frontmatter@abstract@produce{%
  \phantomsection
  \addcontentsline{toc}{abstract}{\abstractname}%
}
\makeatother

\begin{document}

\title{Exploring the Phase Diagram of the Extended Su--Schrieffer--Heeger Spin Model\texorpdfstring{\\}{ }%
on a Digital Quantum Processor}

\author{Xue Qiu}\thanks{These authors contributed equally.}
\author{Yijie Han}\thanks{These authors contributed equally.}
\author{Yijiang Liang}
\author{Jinlong Yu}
\email[Contact author: ]{jinlong.yu.physics@gmail.com}
\affiliation{Center for Theoretical Physics and School of Physics and Optoelectronic Engineering, Hainan University, Haikou 570228, China}

\date{\today}

\begin{abstract}
The Haldane-type symmetry-protected topological (SPT) phase of the extended Su--Schrieffer--Heeger (SSH) spin model competes with a gapped topologically trivial phase and an antiferromagnetic N\'eel phase that spontaneously breaks spin-flip symmetry.
The partial reflection many-body topological invariant (MBTI) $\tilde Z_{\mathcal R}$ has limiting values of $-1$, $+1$, and $0$ in these three phases, respectively.
Measuring $\tilde Z_{\mathcal R}$ requires the partial reflection overlap and the subsystem purities used for normalization, typically obtained via many-body quantum state tomography or randomized measurements in many different bases.
We introduce a $Z$-basis phase marker $Q$ that combines the staggered structure factor and a cell-string correlation, both obtained from measurements in the Pauli-$Z$ basis alone.
For an eight-site chain, $Q$ distinguishes the same three regimes as $\tilde Z_{\mathcal R}$ and approaches the same values deep in each phase.
On the Baihua digital quantum processor, we use classically optimized variational circuits to prepare states representative of all three phases along two cuts of the ground-state phase diagram. The trends in $Q$ extracted from rescaled correlations in selected scans agree qualitatively with noiseless simulations and track the finite-size crossovers of the extended SSH spin model.
This $Z$-basis measurement protocol extends directly to larger quantum circuits and could also probe topological states prepared with ultracold atoms in optical lattices or with Rydberg atom arrays.
\end{abstract}

\maketitle

\section{Introduction}
\label{sec:intro}

Characterizing topological phases on quantum simulators requires observables that distinguish them from both trivial phases and phases with spontaneous symmetry breaking.
In one dimension, symmetry-protected topological (SPT) phases of gapped spin chains can be distinguished by the projective action of symmetry on entanglement degrees of freedom, whose symmetry matrices obey group multiplication up to phase factors~\cite{chen2011classification,schuch2011classifying}.
The Su--Schrieffer--Heeger (SSH) model introduced to describe polyacetylene~\cite{su1979solitons} (see Ref.~\cite{heeger1988solitons} for a review) is a prototype model featuring SPT states~\cite{hasan2010colloquium,qi2011topological,chiu2016classification}.
Here we study its extension -- the extended SSH spin model~\cite{elben2020manybody,takayoshi2010coefficients}, an interacting dimerized chain with alternating bond strengths. Its XXZ interaction has equal spin couplings in the $x$ and $y$ directions and a separately tunable $z$ coupling, leading to competing gapped trivial, Haldane-type topological~\cite{haldane1983continuum,haldane1983nonlinear,pollmann2012symmetry}, and N\'eel antiferromagnetic (AFM) regimes. %

Experiments on Rydberg atoms realized a bosonic SSH SPT phase~\cite{deleseleuc2019observation}.
Digital experiments have prepared SPT phases with next-nearest-neighbor spin exchange~\cite{tan2023realizing} and simulated spin chains on cloud-based superconducting devices~\cite{yu2023simulating}.
In the isotropic bond-alternating Heisenberg chain, Sun \textit{et al.} used computational-basis measurements of string order to distinguish two variationally prepared dimerized states~\cite{sun2023efficient}.
Pennington \textit{et al.} measured strings starting on odd and even sites of a 100-site chain~\cite{pennington2026symmetry}.

With strong easy-axis anisotropy, an AFM regime intervenes between the two dimerizations.
Elben \textit{et al.}~\cite{elben2020manybody} mapped all three regimes numerically using the partial reflection many-body topological invariant (MBTI) $\tilde Z_{\mathcal R}$.
They proposed estimating this normalized overlap between a state and its partially reflected image from randomized measurements in multiple bases.
In this work, we will use the invariant as a numerical reference and will discuss its robust estimation via randomized measurements on a digital quantum processor separately~\cite{liangInPrepRobust}.

Can a single measurement basis resolve all three regimes?
We construct a \emph{$Z$-basis phase marker} $Q$ from two observables that we extract from the same set of Pauli-$Z$ bitstrings.
The staggered structure factor detects AFM correlations, while a cell-string correlation distinguishes the two dimerizations.
The string links endpoint spins through a product of rotations. Its interpretation depends on the inserted symmetry and how the endpoints transform~\cite{pollmann2012detection,haegeman2012order}.
We calibrate $Q$ to give $+1$ for the trivial reference state, $-1$ for the topological reference state, and $0$ for the N\'eel cat state.
To test $Q$ away from these limits, we use the same three states to initialize reflection-symmetric variational circuits.
We optimize the circuits in noiseless classical simulations following the variational quantum eigensolver (VQE) approach~\cite{peruzzo2014variational}, previously applied to molecules and quantum magnets~\cite{kandala2017hardware} (see reviews~\cite{cerezo2021variational,tilly2022variational}).
On the Baihua superconducting quantum processor~\cite{liu2025baihua}, we run the optimized variational circuits to prepare states of an eight-site chain along two cuts through the phase diagram of the extended SSH spin model~\cite{elben2020manybody}.
We track the finite-size crossovers using $Q_{\rm exp}$, the marker extracted from rescaled correlators in the selected scans.
On the easy-plane cut, $Q_{\rm exp}$ changes sign as the chain crosses directly from the trivial to the topological regime.
On the easy-axis cut, $Q_{\rm exp}$ approaches zero in the intervening N\'eel regime.
Both trends agree qualitatively with the noiseless simulations.

This paper is organized as follows.
In Sec.~\ref{sec:model}, we introduce the extended SSH spin model and compare the phase diagrams obtained from $Q$ and $\tilde Z_{\mathcal R}$.
Section~\ref{sec:ansatz} describes the variational circuits for three reference states.
Section~\ref{sec:comparison} compares measurements and simulations along both cuts for one and two variational layers.
We summarize our findings and discuss extensions to larger systems in Sec.~\ref{sec:conclusion}.
Appendix~\ref{sec:readout} describes the readout error mitigation procedure.
We derive the expansions of $Q$ near the three reference states in Appendix~\ref{sec:q-expansion} and analyze the finite-size scaling of the sector gap in Appendix~\ref{sec:gap}.

\section{Model and phase diagram}
\label{sec:model}

\subsection{Hamiltonian and partial reflection}
\label{sec:phasediagram}

We consider the extended bosonic SSH Hamiltonian~\cite{elben2020manybody}
\begin{equation}
H(s,\delta)=\sum_{j=1}^{L-1}t_j
\left[e^{-\delta}(X_jX_{j+1}+Y_jY_{j+1})
+e^\delta Z_jZ_{j+1}\right],
\label{eq:H}
\end{equation}
where $L$ is the even number of sites in the open spin-$1/2$ chain and $X_j,Y_j,Z_j$ are Pauli operators at site $j$. We set the lattice spacing and the overall coupling scale to one.
The alternating bond weights $t_{2r-1}=1-s$ and $t_{2r}=s$ follow the SSH pattern~\cite{su1979solitons}, where cell $r$ contains sites $(2r-1,2r)$.
As the dimerization parameter $s$ increases from zero to one, the stronger bonds shift from within cells to between cells. The chain is uniform at $s=1/2$.
The parameter $\delta$ controls the transverse and longitudinal exchanges $J_{xx}=J_{yy}=e^{-\delta}$ and $J_{zz}=e^\delta$ before multiplication by $t_j$. In the notation of Ref.~\cite{elben2020manybody}, the odd- and even-bond couplings are $J=2(1-s)e^{-\delta}$ and $J'=2se^{-\delta}$. The anisotropy denoted there by $\delta$ corresponds to the ratio
\begin{equation}
\Delta=\frac{J_{zz}}{J_{xx}}=e^{2\delta}.
\label{eq:anisotropy}
\end{equation}
Thus $\delta=0$ gives isotropic exchange, $\delta<0$ favors the $xy$ plane, and $\delta>0$ favors the $z$ axis.
Unless stated otherwise, we consider an eight-site chain with $L=8$.

Elben \textit{et al.} mapped the phase diagram using the partial reflection MBTI $\tilde Z_{\mathcal R}$~\cite{elben2020manybody}. For an interval $I$ with equal halves $I_1$ and $I_2$, it is defined by~\cite{pollmann2012detection,shapourian2017manybody,elben2020manybody}
\begin{equation}
\tilde Z_{\mathcal R}
=\frac{\operatorname{Tr}(\rho_I\mathcal R_I)}
{\sqrt{\left[\operatorname{Tr}(\rho_{I_1}^2)
+\operatorname{Tr}(\rho_{I_2}^2)\right]/2}}.
\label{eq:reflection-mbti}
\end{equation}
Here $\rho_A$ is the reduced density matrix on $A$, and $\mathcal R_I$ reverses the order of sites within $I$ while leaving all other sites unchanged.
The numerator $Z_{\mathcal R}=\langle\mathcal R_I\rangle$ is the partial reflection overlap. Following Elben \textit{et al.}~\cite{elben2020manybody}, we normalize it by the square root of the mean purity of the two halves.
For our eight-site chain we take $I=(3,4,5,6)$, with $I_1=(3,4)$ and $I_2=(5,6)$.
In the gapped dimerized phases, $\tilde Z_{\mathcal R}$ approaches its quantized value when the interval is much longer than the correlation length~\cite{pollmann2012detection,elben2020manybody}. For our four-site interval, deviations can occur near a transition.

\begin{figure}[tbp]
\centering
\includegraphics[width=\columnwidth]{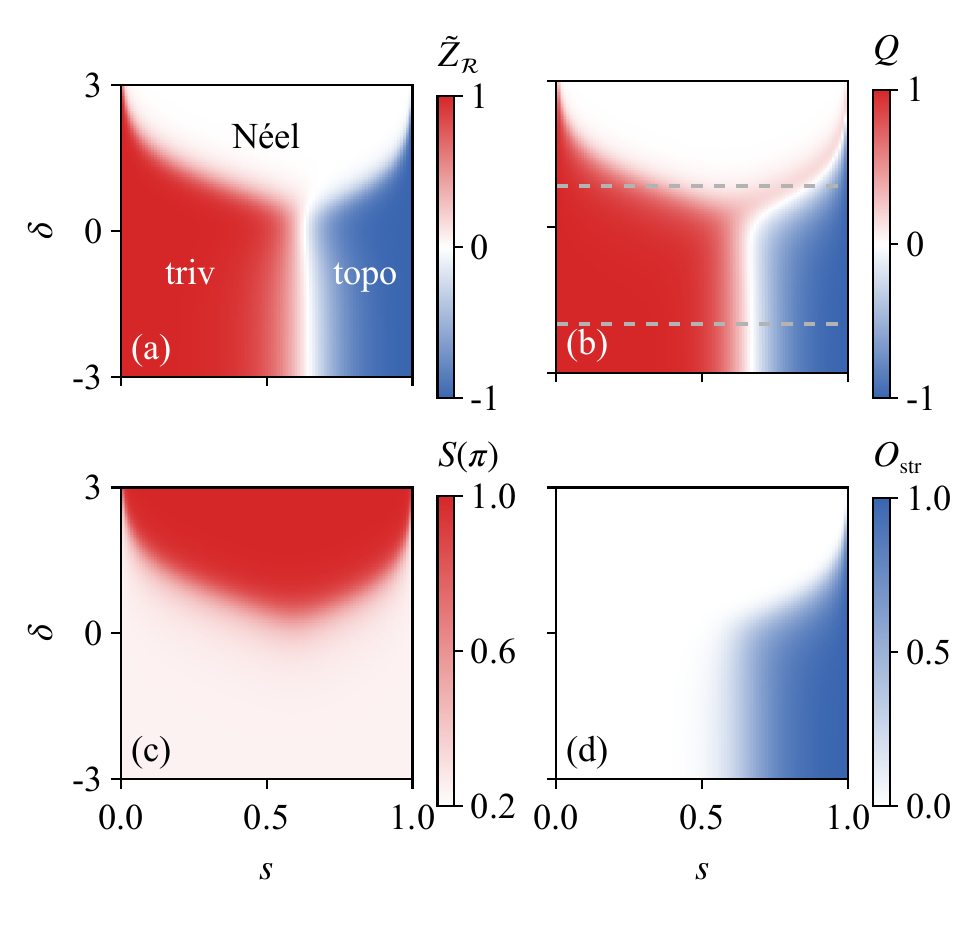}
\caption{Ground-state phase diagram of the eight-site chain.
(a) The partial reflection MBTI $\tilde Z_{\mathcal R}$ [Eq.~\eqref{eq:reflection-mbti}] approaches $-1$ in the SPT regime (topo), $+1$ in the topologically trivial regime (triv), and $0$ in the N\'eel regime.
(b) The $Z$-basis phase marker $Q$ [Eq.~\eqref{eq:Q}] combines (c) and (d) and reproduces the three regimes in (a) on the same color scale. Gray dashed lines mark the scans at $\delta=0.85$ (upper) and $-2$ (lower).
(c) The staggered structure factor $S(\pi)$ distinguishes the N\'eel regime from the two dimerizations but cannot resolve their topological distinction.
(d) A large cell-string correlation $O_{\rm str}$ singles out the topological regime. The weak signals in the trivial and N\'eel regimes do not distinguish them.}
\label{fig:D04}
\end{figure}

Figure~\ref{fig:D04}(a) shows $\tilde Z_{\mathcal R}$ for $L=8$. We diagonalize $H$ in the full Hilbert space and use the lowest eigenvector returned by the solver, even for nearly degenerate levels. We do not impose a spin-flip parity in this calculation.
In the trivial regime (red), singlets form predominantly within cells and $\tilde Z_{\mathcal R}$ approaches $+1$ as $s\to0$.
In the Haldane-type topological regime (blue), singlets form predominantly between cells and $\tilde Z_{\mathcal R}$ approaches $-1$ as $s\to1^-$.
Along the easy-plane cut $\delta=-2$, $\tilde Z_{\mathcal R}$ changes sign in a direct crossover between the two dimerizations.
For strong easy-axis anisotropy, a broad AFM region with $\tilde Z_{\mathcal R}$ near zero opens between them and widens as $\delta$ increases.

The probabilities of $Z$-basis outcomes alone generally do not determine $\tilde Z_{\mathcal R}$. The overlap depends on coherences between reflected spin configurations, and the normalization requires subsystem purities.
Elben \textit{et al.} proposed estimating both quantities using multiple sets of mirror-correlated local random rotations~\cite{elben2020manybody,elben2022toolbox}.
More generally, randomized measurements can yield classical shadows, snapshots used to predict multiple observables~\cite{huang2020predicting}.

To distinguish all three regimes from the same set of $Z$-basis bitstrings, we first look for staggered correlations that identify the AFM region and then for a string correlation that distinguishes the two dimerizations.

\subsection{Structure factor and staggered correlations}
\label{sec:sq}

The conventional longitudinal structure factor $S^{zz}(q)$ has a prefactor $1/L$ in the double sum over spin correlations~\cite{sandvik2010computational}. In Fig.~\ref{fig:D04}(c) we use Pauli operators $Z_j=2S_j^z$ and divide by an additional $L$, giving $S(q)=4S^{zz}(q)/L$, or explicitly
\begin{equation}
S(q)=\frac{1}{L^2}\sum_{j,k}e^{iq(j-k)}\langle Z_jZ_k\rangle.
\label{eq:structure-factor}
\end{equation}
Here $j,k$ run over all sites of the open chain, and $q$ is the wave number in inverse lattice-spacing units.
For a measured bitstring with Pauli outcomes $z_j=\pm1$ (bit $0$ gives $+1$ and bit $1$ gives $-1$), the single-shot value is
\begin{equation}
x_q=\frac{1}{L^2}\left|\sum_j e^{iqj}z_j\right|^2.
\label{eq:structure-shot}
\end{equation}
Averaging over the same bitstrings gives $S(q)$ at any $q$. Since each term in the sum has unit modulus, $0\leq S(q)\leq1$.

At $q=\pi$, neighboring sites enter with opposite signs, so the structure factor equals the second moment of the staggered magnetization,
\begin{equation}
S(\pi)
=\left\langle\left[\frac1L\sum_j(-1)^jZ_j\right]^2\right\rangle.
\label{eq:staggered-moment}
\end{equation}
It detects staggered correlations even when spin-flip symmetry makes the first moment vanish.
For the uniform XXZ chain, Hui \textit{et al.} used the two dominant N\'eel configurations deep in the AFM regime to construct a related staggered correlator averaged over a finite range of separations~\cite{hui2026beyond}.

In Fig.~\ref{fig:D04}(c), $S(\pi)$ is enhanced in the broad easy-axis region where $\tilde Z_{\mathcal R}$ is near zero in panel (a).
Along $\delta=-2$, $S(\pi)$ stays close to $1/4$ even as $\tilde Z_{\mathcal R}$ changes sign.

\begin{figure}[!t]
\centering
\includegraphics[width=\columnwidth]{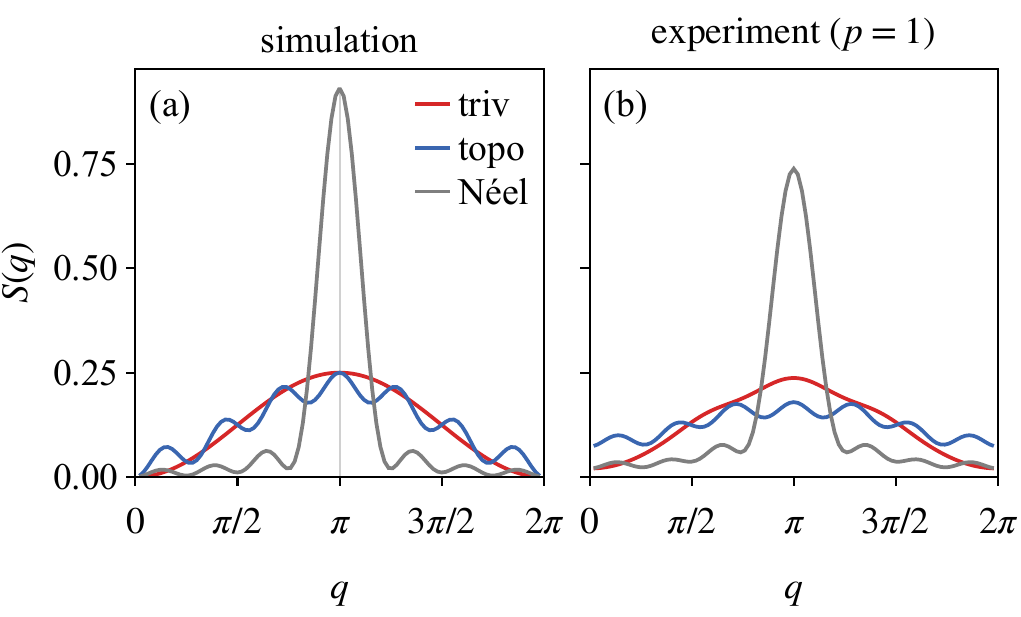}
\caption{Normalized static structure factor $S(q)$ at three representative points. We use $(s,\delta)=(0.01,-2)$ for the trivial regime, $(0.99,-2)$ for the topological regime, and $(0.59,0.85)$ for the AFM regime (labeled N\'eel).
(a) $S(q)$ calculated from the three ground states.
(b) We prepare the three target states using variational quantum circuits (with one variational layer $p=1$) and extract $S(q)$ from the measurements after readout error mitigation.
Both panels use Eq.~\eqref{eq:structure-factor} without further rescaling.
\label{fig:D03}}
\end{figure}

Figure~\ref{fig:D03}(a) compares the computed ground states at one representative point in each regime. The AFM point has a sharp peak at $q=\pi$, whereas the two dimerized points have nearly identical peak heights there.
Figure~\ref{fig:D03}(b) shows separate measurements at the same points. We prepare each state via a variational quantum circuit with one variational layer ($p=1$, Sec.~\ref{sec:ansatz}). After correcting for readout errors as described in Appendix~\ref{sec:readout}, we evaluate $S(q)$ on the same wave-number grid as in panel (a).
The measurements reproduce the AFM peak at $q=\pi$. Its height is lower than in both the exact ground state and the noiseless one-layer simulation. Distinguishing the two dimerizations requires a correlator sensitive to which spins form singlets.

\subsection{Cell-string correlation and the \texorpdfstring{$Z$-basis phase marker $Q$}{Z-basis phase marker Q}}
\label{sec:heatmaps}

To distinguish the two dimerizations with different topology, we use the string correlator introduced by den Nijs and Rommelse~\cite{dennijs1989preroughening} adapted to two-site cells. Let $M=L/2$ and $T_r^z=(Z_{2r-1}+Z_{2r})/2$. Following Sun \textit{et al.}~\cite{sun2023efficient}, we take the first and last cells of the open chain as endpoints and rotate only the intervening cells,
\begin{equation}
C_{\rm str}=
\left\langle T_1^z
\exp\left(i\pi\sum_{r=2}^{M-1}T_r^z\right)T_M^z\right\rangle.
\label{eq:cell-string}
\end{equation}
The identity $e^{i\pi Z_j/2}=iZ_j$ gives $e^{i\pi T_r^z}=-Z_{2r-1}Z_{2r}$. %
For Fig.~\ref{fig:D04}(d), we multiply the signed expectation value by $-4$,
\begin{equation}
\begin{aligned}
O_{\rm str}&=-4C_{\rm str}\\
&=-\left\langle (Z_1+Z_2)
\prod_{r=2}^{M-1}(-Z_{2r-1}Z_{2r})
(Z_{L-1}+Z_L)\right\rangle.
\end{aligned}
\label{eq:measured-string}
\end{equation}
The factor of four cancels the two endpoint factors of $1/2$, and the overall minus sign sets $O_{\rm str}=+1$ in the topological reference state below. This convention does not bound $O_{\rm str}$ to $[0,1]$. The same $Z$-basis bitstrings yield both $O_{\rm str}$ and $S(\pi)$.

The symmetry interpretation of string order requires both a symmetry inserted along the string and endpoints with suitable transformation properties~\cite{perezgarcia2008string,pollmann2012detection}.
Here the string rotates the interior cells by $\pi$ about $z$, and the endpoint spins $T_r^z$ change sign under a $\pi$ rotation about $x$.
For a state in the sector $\sum_r T_r^z=0$, the full-chain string reduces exactly to $O_{\rm str}=-4\langle T_1^zT_M^z\rangle$, since $T_r^z e^{-i\pi T_r^z}=-T_r^z$.
This identity exposes the sensitivity to the open ends. We retain Eq.~\eqref{eq:measured-string} for measurements, which can include other magnetization sectors.
Symmetry-based invariants involving swaps complement string-order diagnostics~\cite{haegeman2012order}.
Experiments have measured related nonlocal correlations in Mott insulators~\cite{endres2011observation} and SPT spin chains~\cite{tan2023realizing}.

We calibrate the $Z$-basis phase marker $Q$ on three eight-site states. Denoting a singlet by $|s_{ij}\rangle=(|0_i1_j\rangle-|1_i0_j\rangle)/\sqrt{2}$, we write the trivial reference state, the topological reference state, and the N\'eel cat state, respectively, as
\begin{subequations}
\label{eq:reference-states}
\begin{align}
|\psi_{\rm triv}\rangle
 &= |s_{12}\rangle |s_{34}\rangle |s_{56}\rangle |s_{78}\rangle,
\label{eq:ref-triv}\\
|\psi_{\rm topo}\rangle
 &= |s_{23}\rangle |s_{45}\rangle |s_{67}\rangle |s_{18}\rangle,
\label{eq:ref-topo}\\
|\psi_{\text{N\'eel}}\rangle
 &= \frac{|01010101\rangle+|10101010\rangle}{\sqrt{2}}.
\label{eq:ref-neel}
\end{align}
\end{subequations}
Each singlet connects opposite sublattices and contributes four to the variance of the staggered sum, giving $S(\pi)=2/L$ for both dimer coverings. In Eq.~\eqref{eq:ref-triv} the end cells have $T_r^z=0$, whereas the end singlet in Eq.~\eqref{eq:ref-topo} gives $C_{\rm str}=-1/4$. In Eq.~\eqref{eq:ref-neel} each cell has zero magnetization and the squared staggered magnetization is unity. The three points in the $(S(\pi),O_{\rm str})$ plane are therefore $(1/4,0)$, $(1/4,1)$, and $(1,0)$.

Matching $Q$ to the values $+1,-1,0$ of $\tilde Z_{\mathcal R}$ at these three noncollinear points fixes the affine combination
\begin{equation}
Q=\frac43-2O_{\rm str}-\frac43S(\pi).
\label{eq:Q}
\end{equation}
Figure~\ref{fig:D04}(b) reproduces the three regimes of panel (a). Along the upper dashed line, $\delta=0.85$, the strong staggered correlations in (c) bring $Q$ close to zero in the intervening AFM region. Along the lower line, $\delta=-2$, $S(\pi)$ changes little, and the growth of $O_{\rm str}$ in (d) drives $Q$ from positive to negative values.

For each of the three ground states in Fig.~\ref{fig:D03}(a), $Q$ and $\tilde Z_{\mathcal R}$ differ by less than $0.01$. To understand their agreement deep in each phase, we expand about the eight-site reference states in Appendix~\ref{sec:q-expansion}. With $x=s/(1-s)$ and $\Delta=e^{2\delta}$, we obtain
\begin{equation*}
Q=\begin{cases}
 1-\Delta x/8+O(x^2), & s\to0,\\
 -1+7\Delta/(4x)+O(x^{-2}), & s\to1^-,\\
 (10/x^2+3x^2)/(4\Delta^2)+O(\Delta^{-4}), & \Delta\to\infty.
\end{cases}
\end{equation*}
These expansions follow the zero-magnetization ground state with even spin-flip parity. The dimer limits hold at fixed $\Delta$, with the end spins forming a singlet as $s\to1^-$. The N\'eel limit holds at fixed $0<s<1$ and selects the even cat state in Eq.~\eqref{eq:ref-neel}.

Near $s=0$ only the increase in $S(\pi)$ contributes to $Q$ at first order. Near $s=1$ the weak end bonds also reduce the edge moments carried by the end cells, weakening $O_{\rm str}$. At the same $\Delta$ and ratio of weak to strong bonds, the linear shift in $Q$ is fourteen times larger in magnitude on the topological side. In the N\'eel regime a single spin exchange reduces the squared staggered magnetization. Its probability gives the leading correction to $Q$.

Thus $Q$ and $\tilde Z_{\mathcal R}$ approach the same three values on the eight-site chain. Both vanish as $\Delta^{-2}$ in the N\'eel limit. In the two dimer limits, however, only $Q$ responds linearly to the weak bonds.

In the thermodynamic limit, translation by one site exchanges odd and even bonds, mapping $H(s,\delta)$ to $H(1-s,\delta)$. The bulk phase boundaries are therefore mirror symmetric about $s=1/2$, with the two dimerizations interchanged for our fixed unit cell.
For $\delta\leq0$, the uniform XXZ chain is gapless and weak dimerization of either sign opens a gap~\cite{takayoshi2010coefficients}. The direct trivial--topological boundary is thus the vertical line $s=1/2$. For $\delta>0$, the uniform chain has N\'eel order~\cite{takayoshi2010coefficients}, and the AFM phase separates the two dimerized phases.

Odd bonds at both ends favor intracell singlets. At $L=8$ and $\delta=-2$, both $\tilde Z_{\mathcal R}$ and $Q$ change sign to the right of $s=1/2$. Appendix~\ref{sec:gap} traces this finite-size shift using the symmetry-sector gap. Its minimum moves from $s=0.64$ to $0.53$ as $L$ grows from $8$ to $32$ [Fig.~\ref{fig:D02a}(b)]. The extrapolated gap at $s=1/2$ is consistent with zero.

Even as $L\to\infty$, $Q$ varies within a phase. This distinguishes the phase marker from the topological invariant $\tilde Z_{\mathcal R}$. In this limit $S(\pi)$ tends to the squared staggered magnetization. At $s=1/2$ each bulk spin belongs to two bonds with first-order exchange amplitude $-1/(2\Delta)$, giving $S(\pi)\to1-2/\Delta^2+O(\Delta^{-4})$ deep in the N\'eel phase. In both dimerized phases $S(\pi)\to0$, but the edge correction to $O_{\rm str}$ persists on the topological side. Taking $L\to\infty$ through the singlet ground states of even open chains at $\delta=0$ and $x\gg1$ gives $O_{\rm str}\to1-1/x+O(x^{-2})$. With the eight-site coefficients of Eq.~\eqref{eq:Q} held fixed, $Q\to-2/3+2/x+O(x^{-2})$.

Other approaches to phase recognition include quantum convolutional neural networks~\cite{cong2019quantum}. For the alternating XXZ chain, Yusen Wu \textit{et al.} classified phases using a kernel of ground-state overlaps~\cite{wu2023quantum}, Ya-Dong Wu \textit{et al.} predicted $\tilde Z_{\mathcal R}$ from simulated Pauli measurements~\cite{wu2024learning}, and Li \textit{et al.} clustered $Z$ and $ZZ$ data after simulated reservoir evolution~\cite{li2026unsupervised}. Here we obtain $Q$ directly from $Z$-basis measurements and use its three reference states to initialize our circuits.

\section{Variational state preparation}
\label{sec:ansatz}

\subsection{Optimization targets}
\label{sec:points}

\begin{figure*}[!tp]
\centering
\includegraphics[width=\textwidth]{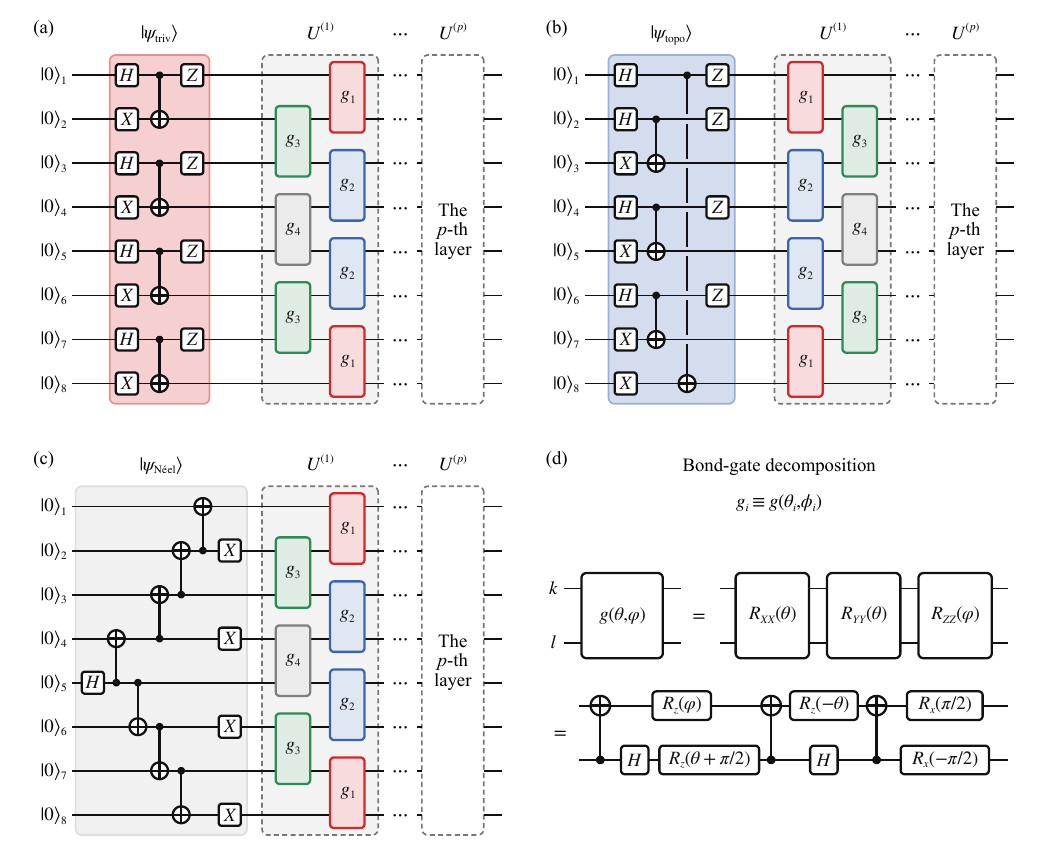}
\caption{%
Three sets of variational circuits to prepare ground states of the extended SSH model. 
(a) The variational circuit starting from a trivial reference state with singlets on odd bonds [Eq.~\eqref{eq:ref-triv}].
(b) The variational circuit starting from a topological reference state with singlets on even bonds and on the end pair $(1,8)$ [Eq.~\eqref{eq:ref-topo}]. The long CNOT crosses the intervening wires without acting on them.
(c) The variational circuit starting from the N\'eel cat state [Eq.~\eqref{eq:ref-neel}].
The sequence $U^{(1)},\ldots,U^{(p)}$ contains $p$ layers with identical structure and independently optimized angles. Within each layer, the labels $g_1$--$g_4$ identify bond groups. Gates with the same label share their $XX{+}YY$ and $ZZ$ angles on mirror-related bonds. At $\delta=0$ the two angles on each bond coincide. The even-bond sublayer acts first in (a) and (c), and the odd-bond sublayer acts first in (b).
(d) The bond gate $g(\theta,\varphi)$ on adjacent sites $k,l$ and its three-CNOT decomposition up to a global phase~\cite{yu2023simulating}. For gate $g_i$, the rotation angles are $\theta=\theta_i$ and $\varphi=\phi_i$. \label{fig:D06}}
\end{figure*}

We optimize the circuits along the two dashed lines in Fig.~\ref{fig:D04}(b) to prepare variational ground states with varying parameters $(s,\delta)$. For each of $\delta=0.85$ and $\delta=-2$, we use $99$ equally spaced values of $s$ from $0.01$ to $0.99$. At every point we start from each of the three reference states in Sec.~\ref{sec:heatmaps}. The branch labels triv, topo, and N\'eel identify the initial state. They do not assign a phase to the output.

The Hamiltonian commutes with the total magnetization $Z_{\rm tot}=\sum_j Z_j$, the global spin flip $G_x=\prod_j X_j$, and reflection of the entire chain $R:j\mapsto L+1-j$. The partial reflection $\mathcal R_I$ in Eq.~\eqref{eq:reflection-mbti} acts only on $I$.
For the chain lengths considered here, all multiples of four, the reference states have $Z_{\rm tot}=0$, $G_x=+1$, and $R=+1$. Together these conditions define the $P=-2$ sector of the conserved operator
\begin{equation}
P=Z_{\rm tot}^2-G_x-R.
\end{equation}

We apply $p$ variational layers to each initial state to obtain $|\psi(\boldsymbol\theta)\rangle=U^{(p)}\cdots U^{(1)}|\psi_{\rm init}\rangle$, where $\boldsymbol\theta$ collects all rotation angles. Following the VQE approach~\cite{peruzzo2014variational,cerezo2021variational,tilly2022variational}, we minimize the energy in noiseless classical simulation,
\begin{equation}
E(\boldsymbol\theta)=\langle\psi(\boldsymbol\theta)|H|\psi(\boldsymbol\theta)\rangle.
\end{equation}
The energy error bounds the infidelity through the gap of the target sector. Let $E_{0,\rm sec}$ and $E_{1,\rm sec}$ be the two lowest energies in this sector and $\Delta_{\rm sec}=E_{1,\rm sec}-E_{0,\rm sec}$. For a nondegenerate sector ground state $|\psi_{0,\rm sec}\rangle$ and a normalized trial state in the same sector, spectral decomposition gives
\begin{equation}
1-|\langle\psi_{0,\rm sec}|\psi(\boldsymbol\theta)\rangle|^2
\leq \frac{E(\boldsymbol\theta)-E_{0,\rm sec}}{\Delta_{\rm sec}}.
\label{eq:energy-fidelity}
\end{equation}
For the same energy error, a smaller gap gives a weaker fidelity bound. Appendix~\ref{sec:gap} examines how this gap narrows near the uniform chain along $\delta=-2$.

\subsection{Variational circuit structure}

Figure~\ref{fig:D06}(a)--(c) shows how we prepare the three initial states. In (a) and (b), Hadamard ($H$), $X$, controlled-NOT (CNOT), and $Z$ gates prepare singlets on the indicated pairs. In (c), a Hadamard gate on site~$5$ and outward CNOT cascades prepare a Greenberger--Horne--Zeilinger (GHZ) state. The final $X$ gates on even sites convert it to the N\'eel cat state. These choices supply different initial entanglement patterns~\cite{ho2019efficient}.

We use a Hamiltonian variational ansatz whose generators follow the interactions in Eq.~\eqref{eq:H}~\cite{wecker2015progress,wiersema2020exploring}. To restrict the search to the target sector~\cite{gard2020efficient}, we give mirror-related bonds the same angles. Each pair of such bonds forms one group, and the central bond forms a group of its own. We denote the odd- and even-bond groups by $\mathcal O_\alpha$ and $\mathcal E_\alpha$, respectively, with $\langle kl\rangle$ a bond in group $\alpha$.
In Fig.~\ref{fig:D06}, $g_1,g_2,g_3,g_4$ correspond to $\mathcal O_1,\mathcal O_2,\mathcal E_1,\mathcal E_2$, respectively. Suppressing the layer index, we write the two sublayers as
\begin{equation}
U_{o}=\prod_{\alpha}\prod_{\langle kl\rangle\in\mathcal{O}_{\alpha}}e^{-i\theta_{o,\alpha}(X_{k}X_{l}+Y_{k}Y_{l})/2}e^{-i\varphi_{o,\alpha}Z_{k}Z_{l}/2},
\end{equation}
\begin{equation}
U_{e}=\prod_{\alpha}\prod_{\langle kl\rangle\in\mathcal{E}_{\alpha}}e^{-i\theta_{e,\alpha}(X_{k}X_{l}+Y_{k}Y_{l})/2}e^{-i\varphi_{e,\alpha}Z_{k}Z_{l}/2}.
\end{equation}
The angles $\theta$ and $\varphi$ control the transverse and longitudinal interactions, respectively. Bonds in a sublayer are disjoint, but the sublayers generally do not commute. We apply $U_e$ first for the triv and N\'eel branches and $U_o$ first for the topo branch.
On a given bond the three Pauli products commute. Writing $R_{AA}(\beta)=\exp(-i\beta A\otimes A/2)$ for $A=X,Y,Z$ gives the bond gate $g(\theta,\varphi)=R_{XX}(\theta)R_{YY}(\theta)R_{ZZ}(\varphi)$ and its three-CNOT decomposition in Fig.~\ref{fig:D06}(d)~\cite{yu2023simulating}.
The $L/2$ mirror groups give $L$ independent angles per layer, halved at $\delta=0$ where $\theta=\varphi$. The ideal layers preserve $Z_{\rm tot}$, $G_x$, and $R$.

The choice of a structured circuit also matters for optimization. In sufficiently random circuits, gradient variances can decrease exponentially with system size~\cite{mcclean2018barren}. Training depends on the locality of the cost~\cite{cerezo2021cost}, initialization~\cite{grant2019initialization}, and depth~\cite{campos2021abrupt}. Noiseless optimization also excludes a source of gradient suppression identified for local Pauli noise~\cite{wang2021noise}.

For $p=1,2$, we optimize each branch independently at each point. We screen zero and random initial angles, refine the low-energy candidates with the limited-memory Broyden--Fletcher--Goldfarb--Shanno (L-BFGS) algorithm~\cite{liu1989limited}, and retain the lowest converged energy in each branch. Independent optimizations can converge to different local minima at adjacent points.
At each depth the simulated correlators and $Q$ come from the branch with the lowest optimized energy at each point. For the hardware scans we sample every seventh point on each cut, starting at $s=0.01$. We execute the lowest-energy branch at $p=1$ and all three branches at $p=2$.

\begin{figure*}[!tp]
\centering
\includegraphics[width=\textwidth]{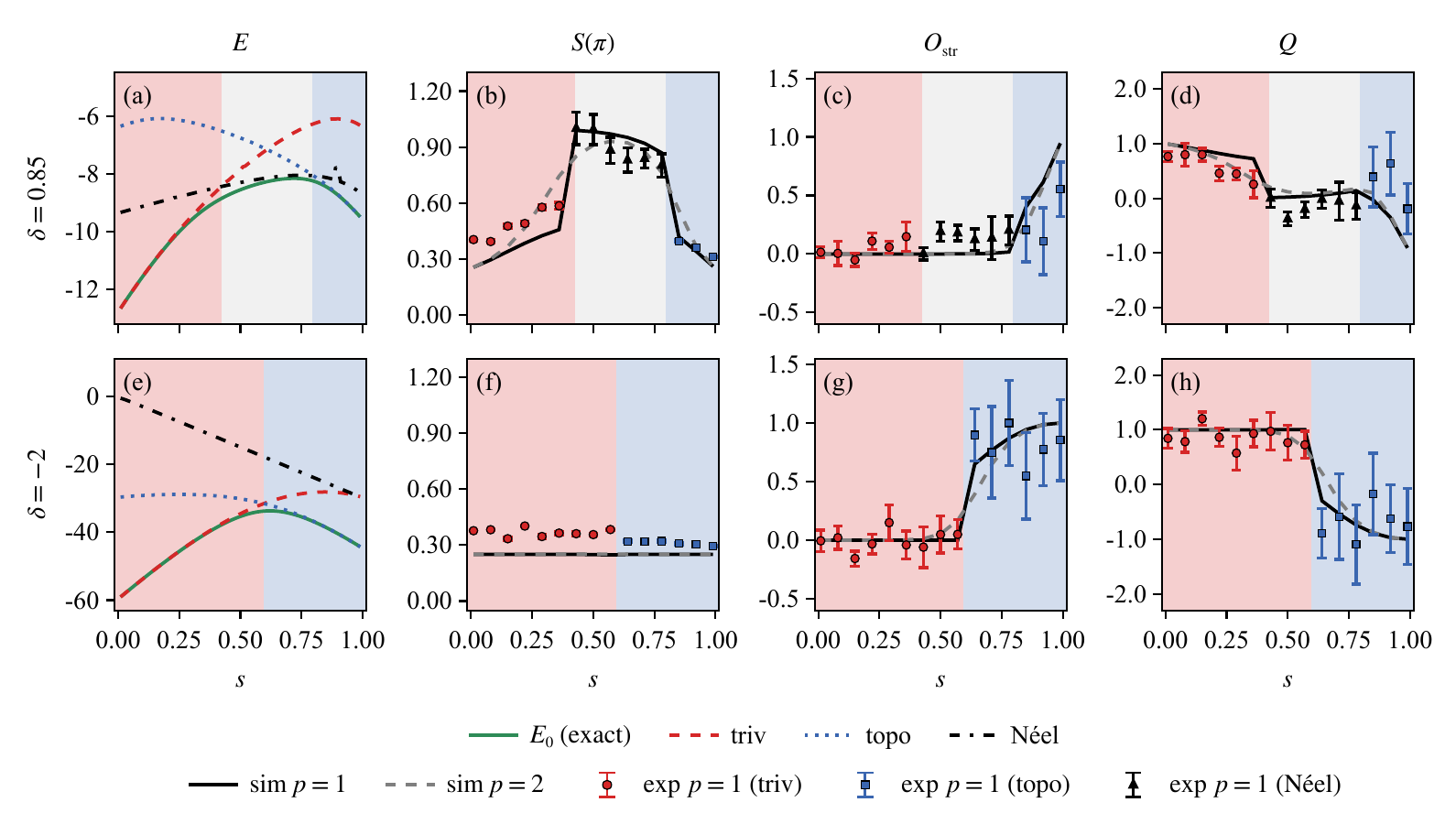}
\caption{Variational energies and measured correlations along $\delta=0.85$ (top) and $\delta=-2$ (bottom).
(a),(e) Exact ground-state energy $E_0$ (green solid) and $p=1$ variational energies for the triv (red dashed), topo (blue dotted), and N\'eel (black dash-dotted) branches. Across each row, shading identifies the branch with the lowest simulated energy at $p=1$.
(b),(f) $S(\pi)$, (c),(g) $O_{\rm str}$, and (d),(h) $Q$. Curves show simulations at $p=1$ (black solid) and $p=2$ (gray dashed). Symbols show $p=1$ measurements for the selected branch (triv, red circles, topo, blue squares, and N\'eel, black triangles). We rescale only the measured correlators by their largest scan averages (Sec.~\ref{sec:comparison}). Error bars give standard errors across scans.
\label{fig:D08D09}}
\end{figure*}

\section{Experiment--simulation comparison}
\label{sec:comparison}

We compare the two circuit depths at the same $15$ values of $s$ on each cut. At each depth we acquire $500$ scans, each covering both cuts. We calibrate the eight-qubit chain once per scan and apply the readout correction to every circuit in that scan (Appendix~\ref{sec:readout}). For each circuit, we extract $S(\pi)$ and $O_{\rm str}$ from the same corrected bitstring distribution.

We use overbars to denote averages over the selected scans. For each depth, we rescale the two correlators by their respective maxima over both cuts and all measured branches,
\begin{equation}
 S_{\rm exp}(\pi)=\frac{\overline{S(\pi)}}{S_{\max}},\qquad
 O_{\rm str,exp}=\frac{\overline{O_{\rm str}}}{O_{\max}}.
\label{eq:hardware-scales}
\end{equation}
We insert these ratios into Eq.~\eqref{eq:Q} to obtain $Q_{\rm exp}$. For $Q_{\rm sim}$ we use the unscaled correlators from Eqs.~\eqref{eq:structure-factor} and \eqref{eq:measured-string}.

We evaluate this rescaling for each window of $10,12,\ldots,500$ consecutive scans. We select the window that maximizes the Pearson correlation between $Q_{\rm exp}$ and $Q_{\rm sim}$ over the $30$ points, averaging the three branch correlations at $p=2$. This selects $16$ consecutive scans at each depth. The comparison thus describes windows chosen for agreement with simulation. Error bars and quoted uncertainties give the standard error of the mean within each selected window, with the scales held fixed.

\subsection{Variational state preparation and detection~at~\texorpdfstring{$p=1$}{p=1}}
\label{sec:one-layer}

Figure~\ref{fig:D08D09}(a,e) compares the three one-layer variational energies with the exact ground-state energy $E_0$ in the full Hilbert space. At each point, we run the branch with the lowest simulated energy, indicated by the shading. The $30$ measured points give $S_{\max}=0.571$ at $(s,\delta)=(0.43,0.85)$ and $O_{\max}=0.089$ at $(0.78,-2)$. %

Along the easy-axis cut $\delta=0.85$, the two correlators reveal three regimes. At small $s$, the string signal is weak and $Q_{\rm exp}$ is positive, as expected for intracell dimerization.
At $s=0.43$--$0.78$, $S_{\rm exp}(\pi)$ rises to $0.80$--$1.00$, forming a broad AFM peak [Fig.~\ref{fig:D08D09}(b)]. This peak brings $Q_{\rm exp}$ close to zero [panel (d)].
At $s=0.85$--$0.99$, $S_{\rm exp}(\pi)$ falls to $0.31$--$0.40$. As the staggered correlations subside, the string signal becomes most pronounced at $s=0.99$ [panel (c)], consistent with intercell dimerization.
The string uncertainties are large on this side of the cut. The values of $Q_{\rm exp}$ have mixed signs and lie above the $p=1$ simulation, so the distinction between the two dimerizations is less clear from $Q_{\rm exp}$ alone.

The easy-plane cut $\delta=-2$ isolates the crossover between the dimerized regimes. The staggered signal changes little, and the rise in $O_{\rm str,exp}$ drives a sign change in $Q_{\rm exp}$ [Fig.~\ref{fig:D08D09}(f)--(h)].
Between the adjacent measured points $s=0.57$ and $0.64$, which bracket the branch change in panel (e), $Q_{\rm exp}$ drops from $0.72\pm0.25$ to $-0.89\pm0.45$.
Its mean remains negative at larger $s$.
Together, the staggered peak on the easy-axis cut and the onset of string correlations on the easy-plane cut distinguish the three regimes of the eight-site chain.

\subsection{Variational state preparation and detection~at~\texorpdfstring{$p=2$}{p=2}}
\label{sec:components}

At $p=2$, the two lowest simulated branch energies differ by less than $0.034$ at every measured point. We run all three branches at each point to test how the initial state affects the measured correlations. All $90$ circuits share the scales $S_{\max}=0.551$ and $O_{\max}=0.193$. At both depths, the small $O_{\max}$ amplifies fluctuations in the rescaled string signal.

\begin{figure*}[!tp]
\centering
\includegraphics[width=\textwidth]{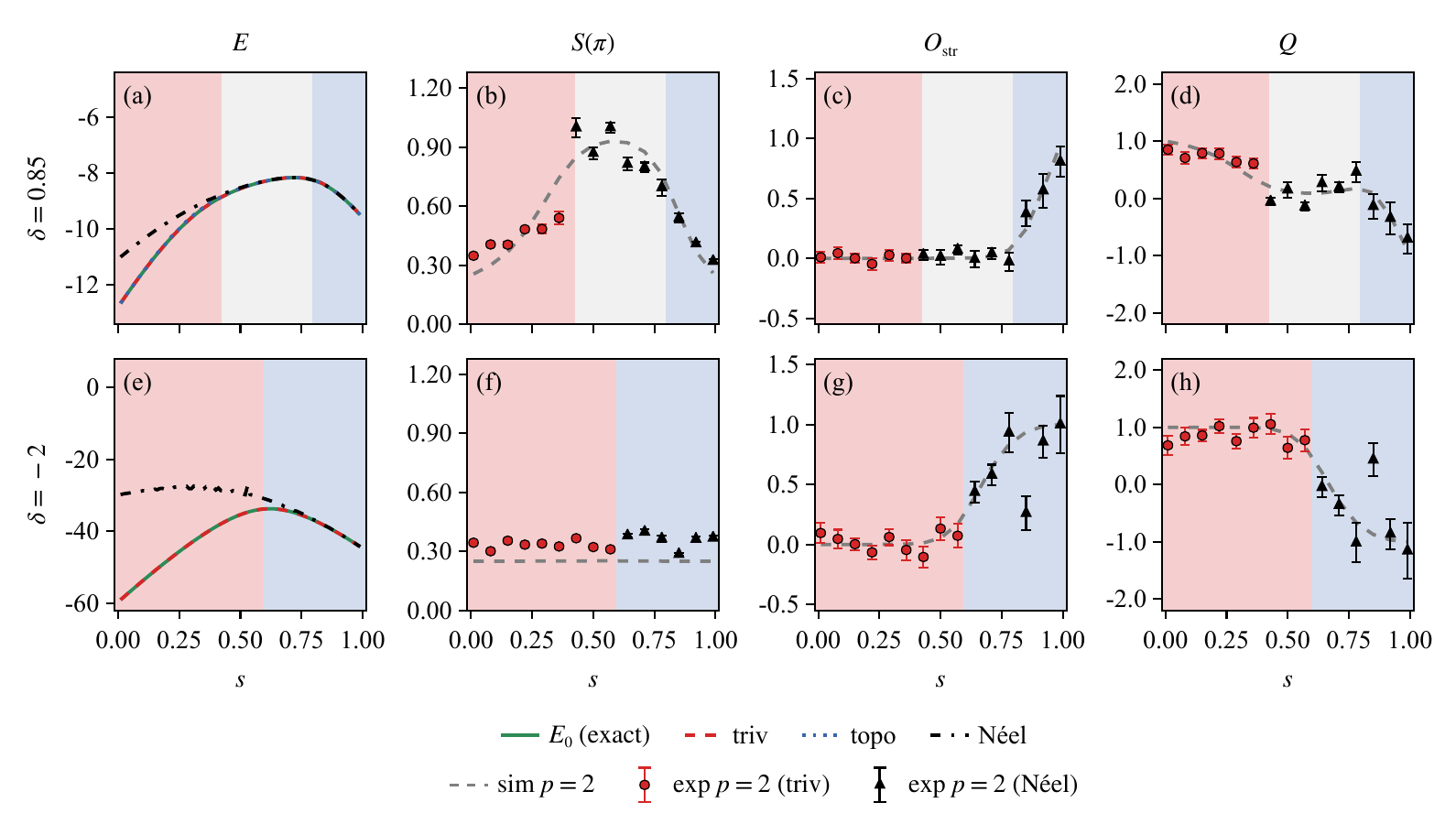}
\caption{Variational state preparation and detection at $p=2$ along $\delta=0.85$ (top) and $\delta=-2$ (bottom).
(a),(e) Exact ground-state energy $E_0$ (green solid) and optimized energies for the triv (red dashed) and N\'eel (black dash-dotted) branches. Panel (a) also shows the topo branch (blue dotted), which nearly coincides with $E_0$ at large $s$.
As in Fig.~\ref{fig:D08D09}, shading indicates the lowest-energy $p=1$ branch (pale red for triv, light gray for N\'eel, pale blue for topo).
(b),(f) $S(\pi)$, (c),(g) $O_{\rm str}$, and (d),(h) $Q$. The rescaled measurements shown at $p=2$ use the trivial reference state in the red regions (red circles) and the N\'eel cat state in the gray and blue regions (black triangles). Error bars give standard errors across scans. Gray dashed curves show the lowest-energy simulation with $p=2$ among all three branches.}
\label{fig:D10}
\end{figure*}

\begin{table}[!ht]
\caption{Averages over both cuts ($30$ points per row). $E-E_0$ is the simulated excess energy for the indicated initial state. For $S(\pi)$, $O_{\rm str}$, and $Q$, the differences $d_S,d_O,d_Q$ compare rescaled measurements with the lowest-energy simulation at each $p$ and $(s,\delta)$. We average their absolute values. In rows labeled by figure number, the initial state varies with $(s,\delta)$.}
\label{tab:components}
\begin{ruledtabular}
\begin{tabular}{llrrrr}
$p$ & Initial state & $E-E_0$ & $|d_S|$ & $|d_O|$ & $|d_Q|$ \\
\hline
$1$ & Fig.~\ref{fig:D08D09} & $0.220$ & $0.09$ & $0.13$ & $0.30$ \\
\hline
$2$ & triv & $0.001$ & $0.11$ & $0.14$ & $0.32$ \\
$2$ & topo & $0.005$ & $0.18$ & $0.28$ & $0.75$ \\
$2$ & N\'eel & $5.060$ & $0.12$ & $0.10$ & $0.31$ \\
$2$ & Fig.~\ref{fig:D10} & $0.107$ & $0.09$ & $0.08$ & $0.20$ \\
\end{tabular}
\end{ruledtabular}
\end{table}

Table~\ref{tab:components} compares all three branches with the lowest-energy simulation at each point. The mean excess energy of the topo branch is only $0.005$, but its mean absolute discrepancy in $Q$ is $0.75$, more than twice the value for either the triv or the N\'eel branch. Its string signal is weak on both cuts. At $\delta=0.85$, $S_{\rm exp}(\pi)$ stays between $0.24$ and $0.30$, missing the AFM peak.

Both effects can bias $Q_{\rm exp}$ upward. Let $d_S$, $d_O$, and $d_Q$ denote the experimental values of $S(\pi)$, $O_{\rm str}$, and $Q$ minus their simulated counterparts. Equation~\eqref{eq:Q} gives
\[
d_Q=-2d_O-\tfrac43 d_S.
\]
Where the topo branch has the lowest simulated energy at $p=2$, the two terms average $+0.76$ and $+0.44$ on the easy-axis cut (five points). On the easy-plane cut (four points), the string term alone averages $+0.55$, close to the total $+0.54$.

The CNOT between qubits $1$ and $8$ in Fig.~\ref{fig:D06}(b) may contribute to this discrepancy. The shortest path between these qubits spans three physical couplings on the ring. Routing this gate can add layers and increase exposure to gate errors and decoherence. The triv and N\'eel circuits use only directly coupled pairs. The transferred readout calibration is also unverified on the ring (Appendix~\ref{sec:readout}), so we cannot isolate the effect of routing.

On Baihua, the topological reference state is thus a less effective starting point for the two-layer ansatz. Figure~\ref{fig:D10} retains the shading of Fig.~\ref{fig:D08D09} to compare the two depths. We keep the same initial state in the red and gray regions and use the N\'eel cat state in place of the topological reference state in the blue regions.

Along $\delta=0.85$, the staggered peak persists, and the rise in the string signal at large $s$ brings $Q_{\rm exp}$ to $-0.71\pm0.26$ at $s=0.99$ [Fig.~\ref{fig:D10}(b)--(d)]. Along $\delta=-2$, $Q_{\rm exp}$ decreases from $0.77\pm0.20$ at $s=0.57$ through $-0.05\pm0.18$ at $s=0.64$ to $-0.36\pm0.18$ at $s=0.71$. Its mean remains negative at larger $s$ except at $s=0.85$ [panel (h)].
Over both cuts, the mean absolute discrepancy in $Q$ is $0.20$ for the branches shown in Fig.~\ref{fig:D10}, compared with $0.52$ for pointwise selection by the lowest simulated two-layer energy.

\section{Conclusion}
\label{sec:conclusion}

In the eight-site extended SSH spin model, the $Z$-basis phase marker $Q$ resolves the same three regimes as the partial reflection MBTI $\tilde Z_{\mathcal R}$.
Both approach $-1$, $+1$, and $0$ deep in the Haldane-type SPT, topologically trivial, and N\'eel regimes, respectively, although $Q$ varies within each regime.
We obtain $Q$ from the staggered structure factor $S(\pi)$ and the cell-string correlation $O_{\rm str}$ measured in the same Pauli-$Z$ basis, without measuring the partial reflection overlap or subsystem purities.

On the Baihua digital quantum processor, we used classically optimized variational circuits to prepare states along two cuts through the phase diagram.
As we varied the bond weight $s$, we tracked the finite-size crossovers using $Q_{\rm exp}$ extracted from the rescaled correlators in the selected scans.
On the easy-plane cut ($\delta=-2$), $Q_{\rm exp}$ changed sign across the direct crossover from the trivial to the topological regime.
On the easy-axis cut ($\delta=0.85$), strong staggered correlations brought $Q_{\rm exp}$ close to zero in the intervening N\'eel regime.
Both trends agree qualitatively with noiseless simulations, although the visibility of the staggered peak at $p=2$ depended on the initial state.

The same $Z$-basis readout extends directly to larger circuits, with a length-dependent recalibration of $Q$ to preserve its three reference values.
With suitable spin encoding, the protocol could also probe topological states using site-resolved images of ultracold atoms in optical lattices~\cite{endres2011observation} or Rydberg atom arrays~\cite{deleseleuc2019observation}.

\begin{acknowledgments}
We thank the Quafu cloud platform team at the Beijing Academy of Quantum Information Sciences (BAQIS) for technical support and access to the Baihua superconducting processor~\cite{liu2025baihua}.
This work is supported by the National Key R\&D Program of China (Grant No.~2025YFA1411601), the National Natural Science Foundation of China (Grant No.~12374478) and the Innovational Fund for Scientific and Technological Personnel of Hainan Province (Grant No.~KJRC2023B11).
\end{acknowledgments}

\appendix

\section{Readout error mitigation}
\label{sec:readout}

We normalize the counts from $1024$ shots per circuit to estimate the measured distribution. We model readout errors as classical transitions between bitstrings using the assignment matrix~\cite{bravyi2021mitigating,cai2023quantum}
\begin{equation}
\mathbf p_{\rm meas}=\mathsf A\mathbf p_{\rm ideal},
\qquad \mathsf A_{ab}=P(a|b).
\label{eq:assignment}
\end{equation}
Here $\mathbf p_{\rm ideal}$ is the computational-basis distribution of the prepared state immediately before readout, $\mathbf p_{\rm meas}$ is the measured distribution, and $P(a|b)$ is the probability of reporting $a$ given an ideal outcome $b$.
For qubit $i$, let $\epsilon_{0,i}=P_i(1|0)$ and $\epsilon_{1,i}=P_i(0|1)$.
We index the probability vectors by recorded bitstrings $a_L\cdots a_1$, with qubit $1$ on the right. The independent-error approximation is
\begin{equation}
\mathsf A=\mathsf A_L\otimes\cdots\otimes\mathsf A_1,\quad
\mathsf A_i=
\begin{pmatrix}
1-\epsilon_{0,i}&\epsilon_{1,i}\\
\epsilon_{0,i}&1-\epsilon_{1,i}
\end{pmatrix}.
\label{eq:tensor-readout}
\end{equation}
One pair of all-zero and all-one preparations suffices to calibrate this tensor-product model~\cite{bravyi2021mitigating}.

When $\mathsf A$ is invertible, $\mathbf v=\mathsf A^{-1}\mathbf p_{\rm meas}$ can have negative components due to sampling noise. Following Ref.~\cite{maciejewski2020mitigation}, we project $\mathbf v$ onto the probability simplex,
\begin{equation}
\mathbf p_{\rm mit}
=\underset{\mathbf p\ge0,\;\mathbf 1^{\mathsf T}\mathbf p=1}
{\operatorname{argmin}}\lVert\mathbf p-\mathbf v\rVert_2^2.
\label{eq:readout-projection}
\end{equation}
Here $\mathbf 1$ is the all-ones vector. We compute the correlators from $\mathbf p_{\rm mit}$. The projection is nonlinear and can introduce finite-sampling bias.

On Baihua, the triv and N\'eel branches use an eight-qubit chain, and the topo branch uses an eight-qubit subchain of a ten-qubit ring.
We calibrate each of the three points in Fig.~\ref{fig:D03}(b) on its own physical qubits. In the repeated scans, we calibrate the eight-qubit chain once per scan and apply that calibration to all circuits in the scan. Its validity on the ring subchain remains unverified.

\section{Perturbative expansions of \texorpdfstring{$Q$}{Q} near the three reference states}
\label{sec:q-expansion}

We derive the ground-state expansions in Sec.~\ref{sec:heatmaps} for the open chain with $L=8$, $x=s/(1-s)$, and $\Delta=e^{2\delta}$. We follow the states in Eqs.~\eqref{eq:ref-triv}--\eqref{eq:ref-neel} in the subspace with $Z_{\rm tot}=0$ and $G_x=+1$ (Sec.~\ref{sec:points}). Each reference state is nondegenerate within this subspace in its respective limit. Define
\begin{equation}
D=\sum_{j=1}^8(-1)^j Z_j,\qquad
B=-(Z_1+Z_2)(Z_7+Z_8).
\end{equation}
Equations~\eqref{eq:staggered-moment} and \eqref{eq:measured-string} then give $S(\pi)=\langle D^2\rangle/64$ and $O_{\rm str}=\langle B\rangle$. The latter identity uses the zero-magnetization constraint.

\subsection{Trivial reference state}

For both dimer expansions we fix $\Delta$ and measure energies in units of $e^{-\delta}\max(s,1-s)$. The ratio of weak to strong couplings is $\lambda=\min(x,1/x)$. We assume $\lambda\ll1$ and $\lambda\Delta\ll1$. The Hamiltonian in these units is
\begin{equation}
\begin{aligned}
H_{\rm d}&=\sum_{j\in{\rm strong}}h_j
             +\lambda\sum_{j\in{\rm weak}}h_j,\\
h_j&=X_jX_{j+1}+Y_jY_{j+1}+\Delta Z_jZ_{j+1}.
\end{aligned}
\end{equation}
The singlet and the zero-magnetization triplet on a strong bond have energies $-2-\Delta$ and $2-\Delta$, respectively. Acting with $Z$ on either spin converts the singlet to this triplet up to a sign. The transverse part of a weak bond changes the magnetization of at least one strong dimer. Its first-order correction is therefore orthogonal to the reference state even after applying $D^2$ or $B$, both diagonal in the $Z$ basis.

Let $|d\rangle$ denote either dimer reference state, and write $|b_j\rangle=Z_jZ_{j+1}|d\rangle$ for a weak bond $j$. The longitudinal coupling $w=\lambda\Delta$ gives $|b_j\rangle$ the first-order amplitude
\begin{equation}
c_j=-\frac{w}{4n_j},
\label{eq:dimer-amplitude}
\end{equation}
where $n_j$ counts the strong dimers touched by the bond. To compute the change in $S(\pi)$, consider the two singlet pairs containing sites $j$ and $j+1$. On $|d\rangle$ their contributions to $D$ are $2(-1)^jZ_j$ and $2(-1)^{j+1}Z_{j+1}$. Only their cross term in $D^2$ connects $|d\rangle$ to $|b_j\rangle$. Thus
\begin{equation}
\begin{aligned}
\langle d|D^2|b_j\rangle&=2(2)(-2)=-8,\\
S_j^{(1)}(\pi)&=\frac{2c_j}{64}(-8)=\frac{w}{16n_j}.
\end{aligned}
\label{eq:dimer-contribution}
\end{equation}
Here $S_j^{(1)}(\pi)$ is the linear contribution of bond $j$ to $S(\pi)$. The factor of two multiplying $c_j$ accounts for the corrections to both the bra and the ket. An interior weak bond thus contributes $w/32$, and a weak bond at an open end contributes $w/16$.

As $s\to0$, $\lambda=x$ and all three weak bonds $j=2,4,6$ are interior bonds. Since $B|\psi_{\rm triv}\rangle=0$, the string correlation has no linear correction. Equations~\eqref{eq:dimer-contribution} and \eqref{eq:Q} give
\begin{equation}
\begin{aligned}
S(\pi)&=\tfrac14+3w/32+O(x^2),\\
O_{\rm str}&=O(x^2),\\
Q&=1-\tfrac43(3w/32)+O(x^2)\\
 &=1-\Delta x/8+O(x^2).
\end{aligned}
\label{eq:q-triv}
\end{equation}

\subsection{Topological reference state}

As $s\to1^-$, $\lambda=1/x$. At $s=1$ the singlets on $(2,3)$, $(4,5)$, and $(6,7)$ leave spins $1$ and $8$ free. The constraint $Z_{\rm tot}=0$ restricts the end pair to the span of $|01\rangle$ and $|10\rangle$. The three bulk singlets have combined spin-flip parity $-1$, so $G_x=+1$ selects the antisymmetric combination $|s_{18}\rangle$ in Eq.~\eqref{eq:ref-topo}. The end singlet contributes to $D$ like any other singlet, but exciting it costs no energy at $s=1$.

With $n_3=n_5=2$ and $n_1=n_7=1$, Eq.~\eqref{eq:dimer-contribution} gives
\begin{equation}
\begin{aligned}
S(\pi)&=\tfrac14+2(w/32)+2(w/16)+O(x^{-2})\\
      &=\tfrac14+3w/16+O(x^{-2}).
\end{aligned}
\end{equation}
The interior bonds excite the central singlet $(4,5)$, which $B$ leaves unchanged. Hence $\langle d|B|b_j\rangle=0$ for $j=3,5$. At the ends, $BZ_1Z_2=BZ_7Z_8=B$ gives $\langle d|B|b_j\rangle=1$. Each end contributes $2c_j=-w/2$, yielding
\begin{equation}
\begin{aligned}
O_{\rm str}&=1-w+O(x^{-2}),\\
Q&=-1+2w-\tfrac43(3w/16)+O(x^{-2})\\
 &=-1+\frac{7\Delta}{4x}+O(x^{-2}).
\end{aligned}
\label{eq:q-topo}
\end{equation}

For comparison, neither dimer expansion of $\tilde Z_{\mathcal R}$ has a linear term. The purities in Eq.~\eqref{eq:reflection-mbti} are stationary because each half of $I$ is pure in the trivial reference state and maximally mixed in the topological reference state. Partial reflection preserves $|\psi_{\rm triv}\rangle$. On $|\psi_{\rm topo}\rangle$ it reverses the central singlet and swaps spins $3$ and $6$, giving
\begin{equation}
\mathcal R_I|\psi_{\rm topo}\rangle
=-\tfrac12(1+X_3X_6+Y_3Y_6+Z_3Z_6)|\psi_{\rm topo}\rangle.
\end{equation}
In either expansion we choose the first-order correction orthogonal to $|d\rangle$, so the identity term gives no linear contribution. Each of the three other terms excites both $(2,3)$ and $(6,7)$, which no single weak bond connects. The reflected state is therefore orthogonal to the first-order correction in both limits.

\begin{figure*}[!tp]
\centering
\includegraphics[width=\textwidth]{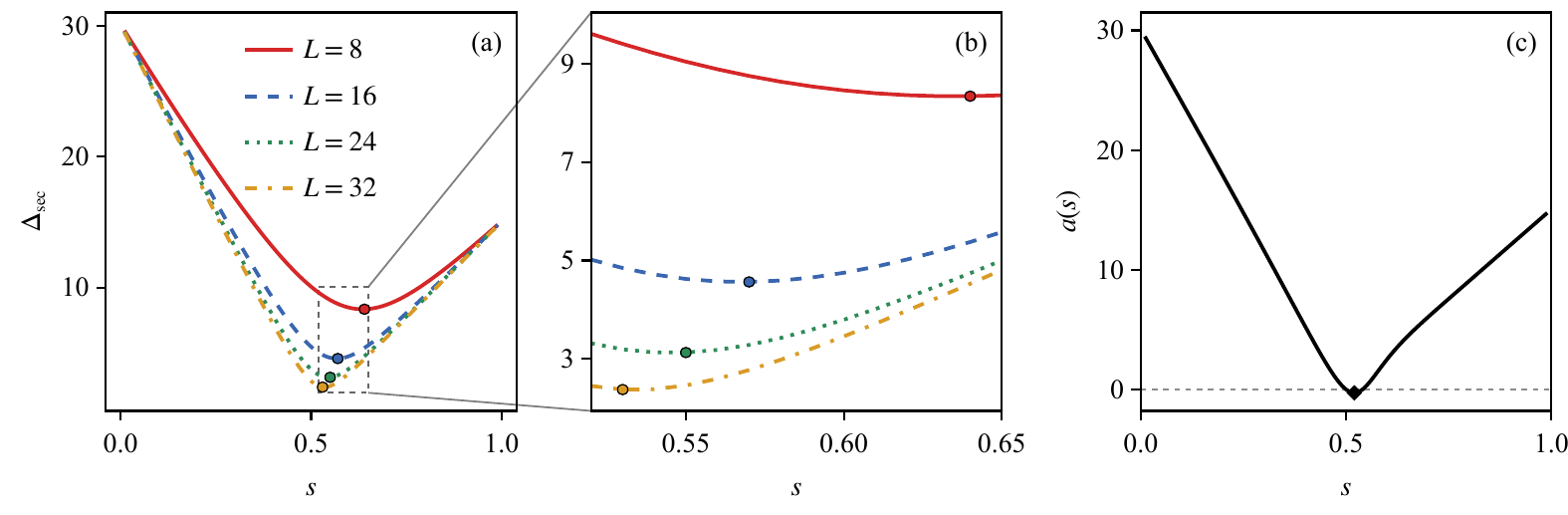}
\caption{Finite-size scaling at $\delta=-2$ in the energy units of Eq.~\eqref{eq:H}.
(a) Sector gap $\Delta_{\rm sec}$ for the four chain lengths $L$ indicated in the legend.
(b) Enlargement of the dashed box in (a) over $s\in[0.52,0.65]$. Circles in (a) and (b) mark the minima for each $L$.
(c) Intercept $a(s)$ from a least-squares fit to Eq.~\eqref{eq:gap-fit} at each $s$. The diamond marks the minimum at $s=0.52$. The dashed line marks zero.
\label{fig:D02a}\label{fig:D02b}\label{fig:D02c}}
\end{figure*}

\subsection{N\'eel cat state}

At fixed $0<s<1$, set $\epsilon=\Delta^{-1}$ and divide Eq.~\eqref{eq:H} by $e^\delta$. The resulting Hamiltonian is
\begin{equation}
H_{\rm I}=\sum_{j=1}^7 t_j
\big[Z_jZ_{j+1}+\epsilon(X_jX_{j+1}+Y_jY_{j+1})\big].
\end{equation}
At $\epsilon=0$ the global spin flip interchanges the two degenerate N\'eel configurations, selecting their even superposition in Eq.~\eqref{eq:ref-neel} for $G_x=+1$. Exchanging spins on bond $j$ has matrix element $2\epsilon t_j$ and makes only the neighboring bonds parallel. The cost is $2(t_{j-1}+t_{j+1})$ with $t_0=t_8=0$, giving
\begin{equation}
a_j=-\frac{\epsilon t_j}{t_{j-1}+t_{j+1}}
=-\epsilon
\begin{cases}
1/x,& j=1,7,\\
1/(2x),& j=3,5,\\
x/2,& j=2,4,6.
\end{cases}
\label{eq:neel-amplitude}
\end{equation}

Each configuration has weight $1/2$ and gives seven distinct bitstrings after one exchange. The total probability of all fourteen is $\sum_j|a_j|^2$ to leading order. Each exchange reduces $|D|$ from $8$ to $4$, taking $D^2/64$ from $1$ to $1/4$. At least one end cell retains zero magnetization, so $B$ remains zero.

The unitary $\prod_{j\ {\rm even}}Z_j$ reverses the sign of $\epsilon$. Its four factors together commute with $G_x$, $Z_{\rm tot}$, $D^2$, and $B$. Thus $S(\pi)$ and $O_{\rm str}$ are even in $\epsilon$, and Eq.~\eqref{eq:Q} gives
\begin{equation}
\begin{aligned}
S(\pi)&=1-\tfrac34\sum_j|a_j|^2+O(\epsilon^4),\\
O_{\rm str}&=O(\epsilon^4),\\
Q&=\sum_j|a_j|^2+O(\epsilon^4)\\
 &=\epsilon^2\left(\frac{2}{x^2}+\frac{2}{4x^2}
                   +\frac{3x^2}{4}\right)+O(\epsilon^4)\\
 &=\frac{10/x^2+3x^2}{4\Delta^2}+O(\Delta^{-4}).
\end{aligned}
\label{eq:q-neel}
\end{equation}
This expansion requires $\epsilon/x\ll1$ and $\epsilon x\ll1$.

Partial reflection flips the four central spins of either N\'eel configuration. Write $u=\epsilon/x$. Two exchanges on bonds $3$ and $5$ produce the reflected configuration. The second restores the intervening bond, so both energy denominators have magnitude $4s$. Summing both orders gives amplitude $2(u/2)^2=u^2/2$. Starting from the opposite configuration requires exchanges on bonds $1$ and $7$, with costs $2s$ and $4s$, giving $2u(u/2)=u^2$. The reverse matrix elements double both contributions.

Reflection also preserves each single-exchange state on bond $3$ or $5$ and connects those on bonds $1$ and $7$ across the two configurations. These overlaps add $2(u/2)^2+2u^2$, giving $Z_{\mathcal R}=11u^2/2+O(\epsilon^3)$. Each half of $I$ has purity $1/2$ at $\epsilon=0$, so Eq.~\eqref{eq:reflection-mbti} gives
\begin{equation}
\tilde Z_{\mathcal R}=\frac{11}{\sqrt{2}\,x^2\Delta^2}+O(\Delta^{-3}).
\label{eq:mbti-neel}
\end{equation}
At $s=1/2$, the coefficients of $\Delta^{-2}$ are therefore $13/4$ for $Q$ and $11/\sqrt{2}$ for $\tilde Z_{\mathcal R}$.

\section{Symmetry-sector gap and finite-size scaling}
\label{sec:gap}

Along $\delta=-2$, the two dimerizations meet at the uniform point $s=1/2$ in the thermodynamic limit. To examine how finite chains approach this limit, we follow the gap entering Eq.~\eqref{eq:energy-fidelity},
\begin{equation}
\Delta_{\rm sec}(L,s)
=E_{1,\rm sec}(L,s)-E_{0,\rm sec}(L,s),
\label{eq:sector-gap}
\end{equation}
where both energies belong to the $P=-2$ sector defined in Sec.~\ref{sec:points}. For $L=8,16,24$, we use sector-resolved sparse diagonalization~\cite{sandvik2010computational} with ARPACK. For $L=32$, we use matrix product states (MPS) and the two-site density-matrix renormalization group (DMRG) for open chains~\cite{schollwock2011density}.

Figure~\ref{fig:D02a}(a) gives $\Delta_{\rm sec}$ at $\delta=-2$ for $L=8,16,24,32$.
The minima in the enlarged interval $s\in[0.52,0.65]$ move toward $1/2$ and decrease with increasing size [panel (b)].
At $s=1/2$, the leading low-energy gaps of the critical open chain scale as $1/L$.
In the open XXZ chain, leading boundary corrections can be expressed as an effective length $L_{\rm eff}=L+\ell$, with a model-dependent shift $\ell$~\cite{sirker2008thermodynamics}.
Expanding $1/(L+\ell)=1/L-\ell/L^2+\cdots$ gives a $1/L^2$ contribution, consistent with boundary-induced finite-size corrections to low-energy levels~\cite{liu2024finitesize}.
To allow for a nonzero gap away from the uniform point, we include a free intercept $a(s)$ and fit the four sizes independently at each $s$,
\begin{equation}
\Delta_{\rm sec}(L,s)\approx a(s)+\frac{b(s)}L+\frac{c(s)}{L^2}
\label{eq:gap-fit}
\end{equation}
with finite-size coefficients $b(s),c(s)$. Panel (c) shows the fitted intercept over the same $99$-point scan as panel (a), in the energy convention of Eq.~\eqref{eq:H}.
The lowest intercept on the scan grid occurs at $s=0.52$, with $a=-0.295$, marked by a diamond in panel (c).
For comparison at the uniform point $s=1/2$, the fit gives $a=-0.0128$, $b=94.75$, and $c=-113.55$. The near-zero intercept is consistent with the gapless uniform-chain prediction.

\bibliography{references}

\end{document}